\documentclass{svproc}
\usepackage{amsmath,amssymb}
\usepackage{xcolor}
\usepackage{url}

\newcommand{\Tr}{\operatorname{Tr}}
\newcommand{\red}{\mathrm{red}}

\begin{document}
\mainmatter

\title{Non-Abelian Quantum Mechanics for Non-BPS Pure D-Brane Black Holes}
\titlerunning{Non-Abelian Non-BPS Pure D-Brane Quantum Mechanics}
\author{Abhishek Chowdhury}
\authorrunning{A. Chowdhury}
\tocauthor{Abhishek Chowdhury}
\institute{School of Basic Sciences, Indian Institute of Technology Bhubaneswar, Argul, Odisha 752050, India, \email{achowdhury@iitbbs.ac.in}}

\maketitle

\begin{abstract}
Three D2 stacks and $N$ anti-D6-branes on $T^6$ form a non-BPS black hole whose area equals that of the BPS D6 case. For one D2-brane per two-torus and $N$ D6-branes, we reduce the BPS superpotential on a Calogero--Moser chart to a function of $2N+1$ complex variables. We extend the abelian non-BPS potential to arbitrary charges. At a strict local minimum with two anti-D6-branes, all three Calogero--Moser equations fail, yet each framing vector still generates the colour space.
\end{abstract}

\section{Introduction}

In type IIA on $(T^2)^3$ take $N_k$ D2-branes on torus $k=1,2,3$ and $N_4$ D6-branes on $T^6$. Reversing the D6 charge flips the quartic invariant $I_4$ while preserving the extremal area $A\propto\sqrt{|I_4|}$~\cite{Ortin,GLS}. Isolated BPS vacua contribute to the helicity trace~\cite{CGMS,CGMS16}. For charges  $(1,1,1,N)$ Shi and Turiaci counted them at small nonzero couplings via modified Calogero--Moser systems~\cite{ST}. With anti-D6-branes no index protects the vacua. We extend the abelian potential~\cite{Mondal,CM26,KM26} to arbitrary charges $(N_1,N_2,N_3,N_4)$ and ask whether, at low classical energy, each framing vector and its images under the anti-D6 adjoints still span the colour space.

\section{BPS Vacua of the $(1,1,1,N)$ System}\label{sec:bps}

In the notation of Ref.~\cite{CM26}, the $U(N_k)$ adjoints $\Phi^{(k)}_m$ describe positions or Wilson lines on torus $m$, and the $N_k\times N_\ell$ matrices $Z^{(k\ell)}$ describe strings stretched between the branes. For charges $(1,1,1,N)$ fix the six shift symmetries by $\Phi^{(1)}_m=\Phi^{(2)}_1=\Phi^{(2)}_2=\Phi^{(3)}_3=0$. For nonzero couplings $c^{(k\ell)}=c^{(\ell k)}$, set by the background metric and $B$-field on $T^6$, BPS vacua are critical points of the superpotential $\mathcal W$ modulo complexified gauge~\cite{CGMS,CGMS16,ST}. The other D2 adjoints impose $Z^{(k\ell)}Z^{(\ell k)}=-c^{(k\ell)}\neq0$ on the D2 pairs. The D6 adjoint equations are
\begin{equation}
 S_k\equiv Z^{(4k)}Z^{(k4)}+\big[\Phi^{(4)}_\ell,\Phi^{(4)}_m\big]+c^{(k4)}I_N=0,\qquad (k,\ell,m)\ \text{cyclic}.
 \label{eq:CM}
\end{equation}
The multiplier $\Phi^{(4)}_1$ imposes $S_1=0$. Modulo $GL(N,\mathbb C)$ this constraint defines the framed Calogero--Moser space~\cite{Wilson}. Here the framing vector $Z^{(41)}$ is cyclic, i.e.\ words in $\Phi^{(4)}_2,\Phi^{(4)}_3$ acting on it span the colour space $\mathbb C^N$. Take $\Phi^{(4)}_2=\operatorname{diag}(\lambda_i)$ with distinct nonzero eigenvalues. Gauge-fix $Z^{(41)}=(1,\ldots,1)^t$ and $Z^{(12)}=Z^{(23)}=1$. Then $S_1=0$ gives $(Z^{(14)})_i=-c^{(14)}$ and $(\Phi^{(4)}_3)_{ij}=c^{(14)}/(\lambda_i-\lambda_j)$ for $i\ne j$. The diagonal of $S_3=0$ fixes $s_i(Z^{(34)})_i=-c^{(34)}$ with $s_i=(Z^{(43)})_i$. Since $\lambda_i\ne0$, stationarity fixes $Z^{(42)},Z^{(24)}$. With $x=Z^{(13)}\ne0$, $\mathcal W/\sqrt2$ reduces to
\begin{multline}
 \mathcal W_\red=c^{(12)}c^{(23)}x-\frac{c^{(31)}}{x}-c^{(24)}\sum_i\lambda_i+c^{(14)}c^{(34)}\sum_{i\neq j}\frac{s_j}{s_i(\lambda_i-\lambda_j)}\\
 +\sum_i\Big[\frac{(c^{(12)}c^{(14)}-c^{(34)}/s_i)(1-c^{(23)}s_i)}{\lambda_i}+\frac{c^{(34)}x}{s_i}+\frac{c^{(31)}c^{(14)}s_i}{x}\Big],
 \label{eq:Wred}
\end{multline}
in $2N+1$ complex variables, down from $3N^2+6N+9$ on the shift slice. At $c^{(12)}=c^{(23)}=c^{(31)}=-1$ and $(c^{(14)},c^{(24)},c^{(34)})=-(2,3,5)$, Gr\"obner bases~\cite{Singular} give 12 and 112 simple ordered critical points on this chart for $N=1,2$. Dividing by the $N!$ orderings of the $\lambda_i$ recovers the 12 and 56 vacua of Refs.~\cite{CGMS,CGMS16,ST}.

\section{The Non-BPS Theory}\label{sec:nonbps}

 With anti-D6-branes each undeformed triple preserves four supercharges, none common to all four stacks~\cite{Mondal}. We extend the sum of squares in Eqs.~(2.7) and (5.3)--(5.9) of Ref.~\cite{CM26} to arbitrary charges $(N_1,N_2,N_3,N_4)$, using these subalgebras only as labels, not as symmetries of the three-stack truncations. The triple without stack $p$ carries $p$ primes ($p=0$ for $123$). The scalar of $\Phi^{(k)}_{m,p}$ is $\phi^{(k)}_m$ for $p=0$ or $p=m$, and $-\mathrm i\phi^{(k)\dagger}_m$ otherwise. For pairs $k\ell=12,23,31,14,24,34$ take tori $m=3,1,2,1,2,3$. Their two triples have prime counts $f=0,0,0,3,3,1$ and $g=3,1,2,2,1,2$. Writing $P_p^{(k\ell)}=N_\ell\Tr\Phi^{(k)}_{m,p}-N_k\Tr\Phi^{(\ell)}_{m,p}$, we take
\begin{equation}
 \mathcal W_1+\mathcal W_3=\sqrt2\sum_{(k\ell)}\Big[\Tr\big(\Phi^{(k)}_{m,f}Z^{(k\ell)}Z^{(\ell k)}\big)-(k\leftrightarrow\ell)+c'_{k\ell}P^{(k\ell)}_f+c''_{k\ell}P^{(k\ell)}_g\Big].
 \label{eq:W}
\end{equation}
In $\mathcal W_2/\sqrt2$ trace each oriented triangle once, with a minus sign only for $1\to3\to4\to1$. On each edge use $Z^{(k\ell)}$ in triangle $f$ and $Z'^{(k\ell)}$ with scalar $-\mathrm i z^{(\ell k)\dagger}$ in triangle $g$. With $\mathcal W_4/\sqrt2=-\sum_k(-1)^{\delta_{k2}}\Tr(\Phi_1^{(k)}[\Phi_2^{(k)},\Phi_3^{(k)}])$, dropping the primes recovers the BPS superpotential. For each field sum the cyclic derivatives of $\sum_i\mathcal W_i/\sqrt2$ over its primed and unprimed copies before inserting scalars. These residuals $F$ give $V=2\sum_F\Tr F^\dagger F+V_D+V_{\rm gauge}$ with unprimed $V_D$, $V_{\rm gauge}$ of Ref.~\cite{CM26} and Fayet--Iliopoulos parameters obeying $\sum_k N_k c^{(k)}=0$.
Pair~24 uses triple 124, as in Ref.~\cite{Mondal} and Eq.~(5.6) of Ref.~\cite{CM26}. Since 134 omits stack 2, we replace two primes by three in Eq.~(5.4) of Ref.~\cite{CM26} and the vector assignment after Eq.~(5.7). At unit ranks $\phi^{(4)}_2\to-\mathrm i\phi^{(4)\dagger}_2$ on our shift slice relates the two scalar potentials. For $N_4>1$ it reverses the $D$-term commutator $[\phi^{(4)}_2,\phi^{(4)\dagger}_2]$.

\paragraph{The $(1,1,1,N)$ System.} Couplings enter only through $c_{k\ell}=c'_{k\ell}+c''_{k\ell}=c_{\ell k}$. In Eq.~\eqref{eq:CM} replace $c^{(k4)}$ by $c_{k4}$ and call $S_k$ the Calogero--Moser defects. With $\|F\|^2=\Tr F^\dagger F$, the residuals $-S_k$ of $\Phi^{(4)}_k$ and $\Tr S_k$ of $\Phi^{(k)}_k$ contribute to
\begin{equation}
 V_F=4\sum_{k<\ell\leq3}\big|Z^{(k\ell)}Z^{(\ell k)}+c_{k\ell}\big|^2+2\sum_{k=1}^3\big(\|S_k\|^2+|\Tr S_k|^2\big)+2\sum_{k\neq\ell}\|F^{(k\ell)}\|^2,
 \label{eq:VF}
\end{equation}
where the string residuals $F^{(k4)},F^{(4k)}$ involve $\Phi_k^{(4)\dagger}$. Varying $\Phi_k^{(4)}$ couples $S_\ell,S_m$ to string and $D$-terms. Stationarity need not imply $S_k=0$. At coincident noncompact positions we minimize $V$ modulo $(U(1)^3\times U(N))/U(1)_{\rm diag}$. If the framing $Z^{(4k)}$ generates only $r<N$ dimensions under $\Phi_\ell^{(4)},\Phi_m^{(4)}$, the complementary block of $S_k$ has trace $(N-r)c_{k4}$. Applying Cauchy--Schwarz in Eq.~\eqref{eq:VF} and minimizing over the other block trace gives $V\geq 2(N-r)(N+1)|c_{k4}|^2/(r+1)$.\par
 At $N=2$ expand the traceless adjoints $\hat\Phi_k=\sum_a(Y_{a,2k-1}+\mathrm iY_{a,2k})\sigma_a/\sqrt2$ in Pauli matrices. For $Y\in\mathbb R^{3\times6}$ and its $3\times3$ Gram matrix $Q=YY^t$,
\begin{equation}
 2\sum_{k<\ell}\big\|[\hat\Phi_k,\hat\Phi_\ell]\big\|^2+\tfrac12\Big\|\sum_k[\hat\Phi_k,\hat\Phi_k^\dagger]\Big\|^2=2\big((\Tr Q)^2-\Tr Q^2\big),
 \label{eq:gram}
\end{equation}
so the quartic vanishes exactly when $\operatorname{rank}Q\leq1$, i.e.\ all $\hat\Phi_k,\hat\Phi_k^\dagger$ commute. Its gradient is $8[(\Tr Q)I_3-Q]Y$. All other terms are at most quadratic in the adjoints. At fixed strings and $Q$ the 30 real adjoint equations are linear. We solve them where invertible. On a string gauge slice of codimension six, the 30 string equations and $Q=YY^t$ form 36 real equations, in place of 60 unknowns.

Take $c_{k\ell}=(4/3,14/11,6/5,10/7,24/13,26/17)$ in the above order and $c^{(k)}=(2,4,6,-6)$. The lowest minimum found in 2000 starts has $V\simeq4.4623$. A rational contraction test and a positive transverse Hessian on its ball prove strict local minimality modulo gauge, translations and shifts. All twelve strings are nonzero, the anti-D6 adjoints do not commute and $\|S_k\|\approx0.40$, $0.49$, $0.43$. Since $V<300/49=\min_k3|c_{k4}|^2$ (the bound at $r=1$), all three framings are cyclic, as for any configuration below it. Minimality is local, and large fields are left aside.

\subsubsection*{Acknowledgments.}
The work of A.C. is supported by the IIT Bhubaneswar Seed Grant SP-103. The author used ChatGPT, Claude and Gemini for organizing the literature, secondary numerical cross-checks and LaTeX formatting, and takes full responsibility for the paper; numerical data are available on request.

\end{document}